\documentclass[11pt,a4paper]{article}
\usepackage[margin=27mm]{geometry}
\usepackage{amsmath,amssymb,amsthm,booktabs}
\usepackage[colorlinks,linkcolor=teal,citecolor=teal]{hyperref}
\usepackage{tikz}
\newcommand{\F}{\mathbf F}
\newcommand{\wt}{\operatorname{wt}}
\newcommand{\soft}{\widetilde O}
\theoremstyle{definition}
\newtheorem{thm}{Theorem}\newtheorem{lem}[thm]{Lemma}\newtheorem{cor}[thm]{Corollary}
\title{Additive Certificates for Multiplicity Interpolation\\ on Affine Subspace Lists}
\author{Mingjie Hu\thanks{School of Mathematical Sciences, Peking University.}}
\date{}
\begin{document}
\maketitle
\begin{abstract}
Consider bivariate interpolation in characteristic $p$ with an affine prime-field subspace of allowed values at each node. We prove that below $N=\sum_x m_x$, counting each node once, feasibility in weighted degree is unchanged when the $Y$-exponents are restricted to zero and powers of $p$. The proof extracts a linearized polynomial from the highest base-$p$ digit-sum layer of a certificate. For equal list sizes the least feasible uniform multiplicity, when finite, is a power of $p$. In characteristic two, changing one erased coordinate at a single node can raise this minimum from $2$ to $(v-1)/2$ at $v$ nodes. For each fixed uniform multiplicity $m$ and fixed $p$, supplied direction bases of dimension $O(\log v)$ allow a feasibility test and construction of one certificate when feasible in $\soft(v)$ field operations. Searching for the least order costs more in general under our bound. Message extraction is a separate problem.
\end{abstract}
\section{Introduction}
Suppose that each of seventeen Reed--Solomon symbols has lost one bit. Symbols 2 through 17 have lost the same bit, while symbol 1 has lost a different bit. For messages of degree at most eight, the least multiplicity at which the interpolation problem studied here has a solution is two. Change the missing bit at symbol 2 to match that at symbol 1, and the least multiplicity rises to eight. The number of candidates at every position stays the same.

This example concerns a polynomial equation used to recover messages. In the interpolation step of list decoding, one seeks a nonzero bivariate polynomial $Q(X,Y)$ that vanishes to prescribed orders at candidate points. A weighted degree bound then forces every compatible message $h$ to satisfy $Q(X,h(X))=0$. The orders control both the number of vanishing conditions and the degree budget. Even when a suitable polynomial exists, the smallest orders that permit one can depend on the geometry of the candidate sets.

Bit erasures give these sets a particularly simple form. In a fixed binary basis, the missing coordinates span a subspace and the known coordinates specify a translate. Over a field of characteristic $p$, we allow any translate of a finite $\F_p$-subspace at each node. This suggests searching among polynomials that are affine over $\F_p$ in the second variable. Such a search uses only the exponents $0,1,p,p^2,\ldots$. If the search fails, could a polynomial involving the omitted exponents still succeed?

\paragraph{Main results.}
Theorem~\ref{main} answers this question in the negative for the strict degree bound in~\eqref{def}. The reduction preserves every prescribed node order, even when the orders and the list sizes vary. Furthermore, changing the translates while keeping the direction spaces fixed leaves feasibility unchanged.

For equal list sizes we then ask for the first feasible uniform order $T$. Theorem~\ref{down} shows that every finite $T$ is a power of $p$. Theorem~\ref{gap} explains the opening example and gives a family on $v$ nodes for which changing one erased coordinate at a single node raises $T$ from $2$ to $(v-1)/2$. This latter value is the maximum for the parameters of the construction.

\paragraph{Relation to earlier work.}
Multiplicity interpolation occurs in Guruswami--Sudan list decoding~\cite{gs} and in Koetter--Vardy soft-decision decoding~\cite{kv}. In the latter setting several candidate values can share an abscissa. Jiang and Narayanan~\cite[Theorems 1--2]{jn} study how to assign multiplicities over a binary erasure channel. We fix the multiplicities before testing feasibility and require a common order for the candidates at each node.

An earlier completion algorithm~\cite[Theorem 4.1]{hu} constructs a binary additive interpolant under a sufficient inequality. It then recovers a message and the dimension of the solution space or reports inconsistency. Here the question concerns the interpolation step alone. Table~\ref{comparison} distinguishes the existence question from the choice of algorithm used to solve the resulting system.

\begin{table}[htbp]\centering\small
\caption{Multiplicity interpolation for lists of candidate values.}\label{comparison}
\begin{tabular}{@{}p{.455\linewidth}p{.49\linewidth}@{}}\toprule
Earlier results & Question addressed here\\\midrule
Multiplicity assignment and erasure guarantees~\cite{jn,kv} & Which uniform order first permits a certificate for the given directions (Theorems~\ref{down} and~\ref{gap})?\\[5pt]
A sufficient condition for binary additive interpolation~\cite{hu} & Can unrestricted interpolation succeed when additive interpolation fails (Theorem~\ref{main})?\\[5pt]
Repeated abscissas~\cite[Sec.~4.4]{ch} and prescribed exponent sets~\cite[pp.~10--11]{jb} & Which exponents suffice, and how can one use direction bases in place of full lists (Section~\ref{compute})?\\\bottomrule
\end{tabular}\end{table}

\section{Preliminaries and problem formulation}
Let $F$ have characteristic $p$, let $x$ range over $v$ distinct elements of $F$, and give each node a nonempty finite list $S_x$ and an integer $m_x\ge1$. Fix an integer $D\ge1$. Put
\[
 N=\sum_x m_x,\quad W=\prod_x(X-x)^{m_x},\qquad
 \wt\Big(\sum_j Q_jY^j\Big)=\max_{Q_j\ne0}(\deg_X Q_j+Dj).
\]
A certificate is a nonzero $Q\in F[X,Y]$ satisfying
\begin{equation}\label{def}
 \wt Q<N,\qquad Q\in(X-x,Y-y)^{m_x}\quad(\forall x,\ y\in S_x).
\end{equation}
The ideal condition says that all Hasse derivatives of total order below $m_x$ vanish at $(x,y)$. For any message polynomial $h$ of degree at most $D$ with $h(x)\in S_x$ everywhere, $W$ divides $Q(X,h(X))$. Its degree is below $N$, so it vanishes identically. This gives a polynomial equation for the possible messages. Extracting and checking the messages is a separate step.

For an affine list $S_x=a_x+U_x$, the offset $a_x$ records a choice of origin. If one bit is missing, $U_x=\{0,u_x\}$, where $u_x$ is the corresponding basis element. Thus two lists of size two may have different directions even if their offsets agree.

\section{Completeness of additive interpolation}
\begin{thm}\label{main}
Suppose $S_x=a_x+U_x$ for finite $\F_p$-subspaces $U_x\subset F$. Whenever \eqref{def} is feasible, it has a certificate of the form
\begin{equation}\label{add}
 A(X)+\sum_{Dp^i<N}B_i(X)Y^{p^i},\qquad i\ge0.
\end{equation}
Feasibility depends only on the direction spaces and is independent of the offsets.
\end{thm}
We call \eqref{add} affine additive. The theorem concerns existence. For example, in odd characteristic over three distinct nodes with singleton lists $\{0\}$, $D=1$ and $m_x=1$, both $Y$ and $Y^2$ work. More generally, the full space may contain many products outside \eqref{add}.

\paragraph{Proof idea.} Dividing by $W$ converts the degree bound into a negative weight condition. Locally, the denominators that can occur are controlled by the polynomial vanishing on $U_x$. To combine these local descriptions, we keep the terms whose $Y$-exponents have the largest base-$p$ digit sum. In this layer the products of additive polynomials behave like products of linear forms. A degree argument then finds one additive factor of negative weight in a suitable basis.

Let $R=F[X]$, $K=F(X)$ and use numerator degree minus denominator degree for elements of $K^*$. Let $Q$ be a certificate satisfying \eqref{def}. Fix $n\ge1$ with $\deg_Y Q<p^n$. For positive target orders $h_x$, write $W_h=\prod_x(X-x)^{h_x}$. In the $K$-space with basis $Y^{p^i}$, $0\le i<n$, define
\[
 \Lambda_h=\{V: W_hV\in R[Y],\ W_hV\in(X-x,Y-z)^{h_x}\ \forall x,\ z\in U_x\}.
\]
It is free of rank $n$ over the principal ideal domain $R$, since $R^n\subseteq\Lambda_h\subseteq W_h^{-1}R^n$. We will use $h_x=m_x$ first and smaller orders later.

At a node put $u=X-x$, $b_x=\dim_{\F_p}U_x$, $L_x=p^{b_x}=|U_x|$ and $H=\prod_{z\in U_x}(Y-z)$. This is a monic additive polynomial \cite[Proposition 3.2]{bs}. Indeed adjoining an independent direction $a$ replaces $H$ by $H^p-H(a)^{p-1}H$, starting at $Y$. Its roots are simple.
\begin{lem}\label{local}
Over $R_{(u)}$ a basis of $\Lambda_h$ consists of the following elements of $Y$-degree below $p^n$.
\[
 Y^{p^i}\ (0\le i<b_x),\qquad H^{p^j}/u^{\min(p^j,h_x)}\ (j\ge0).
\]
\end{lem}
\begin{proof}
Other nodes disappear on localization, since multiplying by their node factors to the prescribed powers clears their conditions. The point ideals at $x$ are pairwise comaximal with intersection $(u,H)$, so their $d$th powers intersect in $(u,H)^d$. Monic division gives a unique expansion in $Y^rH^s$ with $0\le r<L_x$. Membership in $u^{-d}(u,H)^d$ is equivalent to
\begin{equation}\label{pole}
 \operatorname{ord}_u c_{rs}\ge-\min(s,d).
\end{equation}
Expanding the multipliers of the generators $u^{-j}H^j$ for $0\le j\le d$ gives necessity. Conversely, for a term satisfying \eqref{pole} use the generator with $j=\min(s,d)$. Before division by powers of $u$, the displayed additive elements form a unit triangular basis by leading degree. Applying \eqref{pole} with $d=h_x$ proves the lemma.
\end{proof}
Write $s=\sum_j s_jp^j$ in base $p$. The following criterion lets us change the orders while keeping the same normalized polynomial $B=Q/W$.
\begin{lem}\label{extract}
Suppose that for every term $Y^rH^s$ occurring locally in $B(X,Y+a_x)$ one has
\begin{equation}\label{cover}
 \sum_j s_j\min(p^j,h_x)\ge\min(s,m_x),
\end{equation}
then $\Lambda_h$ contains a nonzero $V$ with $\wt V<0$.
\end{lem}
\begin{proof}
For $e=\sum e_i p^i<p^n$ replace $Y^e$ by $Z^e_*:=\prod_i Z_i^{e_i}$ and keep only terms of largest digit sum $k=\sum e_i$ in $B$. This gives a nonzero homogeneous element $C$ in
\[
 \mathcal T=K[Z_0,\ldots,Z_{n-1}]/(Z_0^p,\ldots,Z_{n-1}^p).
\]
The homogeneous pieces of $\mathcal T$ are truncated symmetric powers. For the corresponding symmetrized tensor description, see Sun \cite[Definition~3.4 and Eq.~(3.11)]{sun}. We use the monomial description to track the poles imposed by \eqref{pole}.

\emph{Digit products.} The layer has $k>0$, since a certificate in $X$ alone would be divisible by $W$. Write $\ell(V)=\sum_i v_iZ_i$ for $V=\sum_i v_iY^{p^i}$. In a product of $d$ such factors of total $Y$-degree below $p^n$, each carry decreases the digit sum by $p-1$. Terms with a carry vanish in degree $d$ of the truncated ring. Thus the degree-$d$ layer is the product of the $d$ linear forms there. Lower layers may still receive carry terms. Translation by $a_x$ leaves the highest layer unchanged because choosing a constant drops at least one factor.

For any basis $V_0,\ldots,V_{n-1}$ of the additive space, put $I_k=\{\alpha\in\{0,\ldots,p-1\}^n:\sum_i\alpha_i=k\}$. The substitution $Z_i\mapsto\ell(V_i)$ and its inverse descend to $\mathcal T$ since every linear form has zero $p$th power. Hence
\[
 \left\{\prod_i\ell(V_i)^{\alpha_i}:\alpha\in I_k\right\}
\]
is a basis of $\mathcal T_k$. In the local expansion in $Y^rH^s$, distinct leading degrees imply $r+L_xs<p^n$. The digits of $r$ and $s$ give disjoint blocks of indices in the unscaled basis of Lemma~\ref{local}. Distinct pairs give distinct multi-indices. Applying the basis argument at the largest digit sum occurring locally rules out cancellation there, so this largest sum equals $k$.

\emph{Polynomial coordinates.} For a term with coefficient $c_{rs}$ in the translated expansion of $B$, passing to the scaled local product basis replaces its coefficient by
\[
 c_{rs}\,u^{\sum_j s_j\min(p^j,h_x)}\in R_{(u)}
\]
by \eqref{pole} with $d=m_x$ and \eqref{cover}. At irreducibles $\pi$ away from $W$ the standard basis works, since $W$ is a unit there. Fix a global $R$-basis of $\Lambda_h$. At each $\pi$ this and the local basis span the same free $R_{(\pi)}$-module. The transition matrix belongs to $\mathrm{GL}_n(R_{(\pi)})$. Both induced substitutions on the truncated ring have coefficients in $R_{(\pi)}$. The coordinates $c_\alpha$ of $C$ in the global product basis therefore belong to every $R_{(\pi)}$. A reduced fraction with nonconstant denominator has a pole at some irreducible divisor of that denominator. Hence all $c_\alpha$ lie in $R$.

\emph{Predictable degree.} Apply the diagonal substitution $S:Z_j\mapsto X^{Dp^j}Z_j$. By unimodular row operations choose a global basis $V_i$ for which $S\ell(V_i)$ have independent leading forms $L_i$ over $F$. Indeed a dependence permits cancellation of the leading term of a row of maximal degree in the relation by polynomial multiples of other rows. The sum of row degrees decreases and is bounded below by the determinant degree.

Let $w_i=\deg_X S\ell(V_i)$ and $M=\max_{c_\alpha\ne0}(\deg c_\alpha+\sum_i\alpha_iw_i)$ in this basis. At infinity the coefficient of $X^M$ in $S(C)$ is
\[
 \sum_{\alpha\text{ attaining }M}\operatorname{lc}(c_\alpha)\prod_i L_i^{\alpha_i}\ne0.
\]
Indeed the same truncated basis argument applies over $F$ to the independent $L_i$. Each retained monomial $Z_*^e$ gains exactly $D\sum_i e_i p^i=De$ in degree. Consequently
\[
 M=\deg_X S(C)\le\wt B=\wt Q-N<0.
\]
Since $k>0$ and every nonzero $c_\alpha$ has nonnegative degree, some $w_i=\wt V_i$ is negative.
\end{proof}
\begin{proof}[Proof of Theorem~\ref{main}]
Take $h_x=m_x$. Inequality \eqref{cover} holds because capping a sum at $m_x$ gives at most the sum of the capped summands. For the resulting row let $S=W_hV$. Interpolate $a(x)=a_x$ and set
\[
 A=-S(X,a(X))\bmod W_h,\qquad \deg A<\deg W_h.
\]
By additivity $S+A$ agrees with $S(X,Y-a(X))$ modulo $W_h$. Translation carries each direction ideal to the required affine ideal since $a(X)-a_x$ is divisible by $X-x$. This works for any offsets and any target orders obtained in Lemma~\ref{extract}. The nonzero $Y$ part is preserved.
\end{proof}
\begin{cor}For arbitrary lists, affine additive feasibility is equivalent to full feasibility on their prime-field affine hulls.\end{cor}
\begin{proof}
Pure $X$ Hasse derivatives of \eqref{add} are affine in $Y$ over $\F_p$. Positive $Y$ derivatives are independent of $Y$. Thus all conditions extend to the hulls. Apply Theorem~\ref{main} there. Conversely a full certificate on the hulls gives an affine additive one there by Theorem~\ref{main}, which restricts to the original lists.
\end{proof}
\section{The minimum feasible multiplicity}
Theorem~\ref{main} lets us fix the directions and set all offsets to zero. We now vary the common order of vanishing. It is useful to distinguish the existence of some feasible order from the determination of the first such order.

Let $m_x=m$, $P=\prod_x(X-x)$ and let $T$ be the least feasible positive $m$, or infinity. Multiplying by $P$ preserves feasibility at the next order.

\paragraph{Existence at some choice of orders.}
For arbitrary nonempty finite lists let $S=\sum_x |S_x|^{-1}$. There exists a choice of positive node orders for which \eqref{def} is feasible if and only if $S>D$.
Indeed let $e=\deg_Y Q$ and $B_e=[Y^e]Q$. At $x$, the coefficient of $Z^j$ in $Q(x+Z,Y)$ for $j<m_x$ is divisible by $\prod_{y\in S_x}(Y-y)^{m_x-j}$. It vanishes if $|S_x|(m_x-j)>e$. Hence
\[
 \wt Q\ge De+\deg B_e\ge De+\sum_x\max\{0,m_x-\lfloor e/|S_x|\rfloor\}\ge N+e(D-S).
\]
Conversely take a sufficiently large common multiple $M$ of the list sizes and put $m_x=M/|S_x|$. For fixed lists, the number of monomials of weight below $MS$ is $M^2S^2/(2D)+O(M)$, while the number of conditions is $M^2S/2+O(M)$. If $S>D$ the former eventually exceeds the latter. In particular for equal size $L$ the least uniform order is finite exactly when $v>LD$. This count does not determine that order or decide message existence.

\begin{thm}\label{down}
If every list is affine of size $L=p^b$, feasibility at $m$ is equivalent to feasibility at $q=p^{\lfloor\log_p m\rfloor}$ with an affine additive certificate of $Y$-degree at most $qL$. In particular, finite $T$ is a power of $p$.
\end{thm}
\begin{proof}
For the target lattice alone set $p^n=pqL$ and $h_x=q$. Interpolate the coefficients of the node polynomials $H$ to a monic additive polynomial $G(X,Y)$ of $Y$-degree $L$. The rows $Y^{p^i}$ for $i<b$ and $(G/P)^e$ for $e=1,p,\ldots,q$ belong to $\Lambda_h$. Indeed $G$ belongs to each direction point ideal, and multiplying $G^e$ by $P^{q-e}$ gives order at least $q$. The leading $Y$-degrees run through $1,p,\ldots,p^{n-1}$. The diagonal entries before shifting are $1$ for the first $b$ rows and $P^{-e}$ thereafter. Summing the shifts and subtracting $v\sum_{j=0}^{\log_p q}p^j$ gives the shifted determinant degree
\begin{equation}\label{det}
 \Delta(q)=\frac{D(pqL-1)-v(pq-1)}{p-1}.
\end{equation}
\emph{Case $\Delta(q)<0$.} Reduce the displayed independent rows. Their shifted degrees now sum to $\Delta(q)$, so a negative row exists. Restoring the offsets as in Theorem~\ref{main} gives a certificate at $q$ of $Y$-degree at most $qL$. This construction uses no certificate at $m$ and imposes no bound on its degree.

\emph{Case $\Delta(q)\ge0$.} Here \eqref{det} gives $(pq-1)v\le D(pqL-1)$. Since $q\le m<pq$, a certificate $Q$ at $m$ satisfies
\[
 D\deg_Y Q\le\wt Q<mv\le(pq-1)v\le D(pqL-1)<Dp^n.
\]
Now Lemma~\ref{extract} applies with this $n$. Indeed $r+Ls<p^n$ gives $s<pq$, so every occupied digit place is at most $q$ and the left side of \eqref{cover} equals $s$. The resulting row has $Y$-degree at most $p^{n-1}=qL$. Restore the offsets as before.

In either case multiplying a certificate at $q$ by $P^{m-q}$ proves the converse.
\end{proof}
When $p=2$, the condition $\Delta(q)<0$ reads $(2q-1)v>(2qL-1)D$. This recovers the sufficient inequality in \cite[Eq.~(4.1)]{hu} for equal list sizes. The descent argument also covers the complementary case, where the sign alone does not decide feasibility.

\paragraph{Unequal sizes.} Over $\F_2[z]/(z^4+z+1)$ encode $\sum c_i z^i$ by $\sum c_i2^i$. Take $D=1$, nodes $0,1,2$ and respective lists
\[
 \{0,11,2,9\},\qquad\{0\},\qquad\{0,11,7,12\}.
\]
For $m=1,2,3$ the full Hasse matrices have $6,21,45$ columns and ranks $6,21,44$, giving $T=3$. To reproduce the ranks, use columns $X^iY^j$ with $i+j<3m$ and entries $\binom ia\binom jb x^{i-a}y^{j-b}$ for $a+b<m$, taking zero when $i<a$ or $j<b$.

\section{Sensitivity to erasure directions}
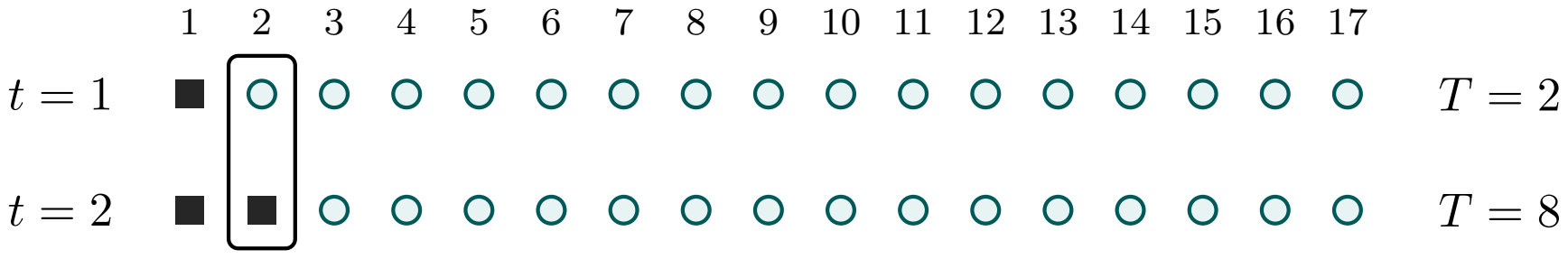
\begin{figure}[htbp]\centering
\begin{tikzpicture}[x=.53cm,y=.85cm,font=\small]
\foreach \i in {1,...,17}{\node[font=\scriptsize] at (\i,1.62) {\i};}
\foreach \t/\y/\val in {1/1/2,2/0/8}{
\node[anchor=east] at (.2,\y) {$t=\t$};
\foreach \i in {1,...,17}{\ifnum\i>\t\relax
\draw[thick,teal!70!black,fill=teal!9] (\i,\y) circle[radius=2.8pt];
\else\fill[black!85] (\i,\y) ++(-3pt,-3pt) rectangle ++(6pt,6pt);\fi}
\node[anchor=west] at (18,\y) {$T=\val$};}
\draw[rounded corners=2pt,thick] (1.54,-.33) rectangle (2.46,1.33);
\end{tikzpicture}
\caption{Missing coordinates for $L=2$, $D=8$ and $v=17$. Circles denote $U$ and squares denote $U'$. The first $t$ nodes use $U'$. The box marks the changed node. The values of $T$ follow from Theorem~\ref{gap}.}\label{directions}\end{figure}

For equal list sizes, $v>LD$ decides whether $T$ is finite. How much can $T$ vary if $v,L,D$ and the nodes are all fixed? Figure~\ref{directions} shows the example from the introduction. In both rows every node has two candidates. Only the second node changes direction.

\begin{thm}\label{gap}
Let $L=2^b$, $D=2^k$ with $b,k\ge1$, and $v=LD+1$. Fix any $v$ distinct nodes in a binary extension field. Let $U,U'$ be coordinate spaces spanned by $b$ elements of a common binary basis, with $b-1$ elements shared. Use translates of $U'$ at the first $t$ nodes and of $U$ elsewhere. Then
\[
 T(1)=2,\qquad T(2)=LD/2.
\]
\end{thm}
\begin{proof}
By Theorem~\ref{main} take zero offsets. Put $H=U\cap U'$, choose $\beta\in U'\setminus H$ and write
\[
 f=\prod_{y\in U}(Y-y),\quad G=\prod_{j>t}(X-x_j),\quad g=v-t,\quad c_i=f(\beta)/G(x_i)\quad(i\le t).
\]
The image of $U'$ under $f$ is $\{0,f(\beta)\}$. At ordinary nodes the order-$m$ ideal is $(G,f)^m$ by comaximality and evaluation on the grid. The products $X^aY^rG^if^j$ for $0\le a<g$, $0\le r<L$, $i,j\ge0$ form a basis by monic division. Those with $i+j\ge m$ span the ideal power, as follows by expanding the multipliers of its generators. Their highest monomials are distinct, so every term of a certificate satisfies
\begin{equation}\label{budget}
 a+Dr+g(i+j-m)+(LD-g)j<tm.
\end{equation}
For $t=1$ and $m=1$ only constant combinations of $G,f$ remain. Evaluating at $(x_1,0)$ and $(x_1,\beta)$ forces both coefficients to vanish. At order two take
\[
 (X-x_1)f(f+c_1G).
\]
Its weight is $2LD+1<2v$. At each allowed point at least two factors vanish, proving the first claim. It is additive in $Y$ since $f(f+c_1G)=f^2+c_1Gf$ and squaring is additive in characteristic two.

Now suppose $t=2$ and $m\le LD/4$ is feasible. Take an affine additive $Q$. Since $g=LD-1$, \eqref{budget} forces $i+j=m$, $r<L/2$ and $a+j<2m$. Consider its unique expansion in powers of $f$ with coefficients of $Y$-degree below $L$. If the leading term in $Y$ is $A(X)Y^{2^h}$ with $h\ge b$, subtract $A(X)f^{2^{h-b}}$. This cancels the leading term because $f$ is monic of degree $2^b$. Frobenius preserves additivity, so the remaining nonconstant exponents are still powers of two. Iteration gives
\[
 Q=R_0(X,Y)+\sum_{j\ge1}A_j(X)f^j,\qquad \deg_Y R_0<L.
\]
By uniqueness, the positive-power coefficients in the grid expansion are exactly these $A_j(X)$, and its bound on $r$ gives $\deg_Y R_0<L/2$. For $y\in H$, $Q(X,y)=R_0(X,y)$ is divisible by $P^m$ and has degree below $mv$, hence vanishes. These $L/2$ roots force $R_0=0$. Factoring $G^m$ from the remaining terms and using $a+j<2m$ gives
\[
 Q=G^m K(X,f/G),\qquad \deg_{\rm total}K<2m.
\]
At each exception $G$ is a unit and $\partial_Y(f/G)\ne0$. The coordinate change preserves order since its invertible linear part preserves the first nonzero homogeneous term. Thus $K(X,Z)$ has order at least $m$ at $(x_i,0),(x_i,c_i)$ for $i=1,2$. Let $C$ be the affine linear interpolant of $c_1,c_2$. Since $C$ has degree at most one, the restrictions to $Z=0$ and $Z=C(X)$ each have degree below $2m$ and two roots of order at least $m$. Both vanish identically. The two monic linear factors are distinct and coprime in $F[X,Z]$ because $C\ne0$. Hence $Z(Z-C(X))$ divides $K$. Since $\beta\notin U$ and $G(x_i)\ne0$, both $c_i$ are nonzero. At each specified point exactly one linear factor vanishes and the other is a unit. Their product therefore has order one. Local orders add under multiplication because the lowest homogeneous parts multiply without vanishing. Dividing reduces the degree bound by two and the required order by one. Iteration forces $K=0$, a contradiction.

Theorem~\ref{down} now excludes every $m<LD/2$. At $q=LD/2$, \eqref{det} gives $\Delta(q)=1-D<0$, proving existence.
\end{proof}
For fixed field, nodes, $D$ and list sizes, let $T_{\max}$ be the maximum of $T$ over all such affine lists. The determinant bound gives $T_{\max}\le LD/2$, and the two-exception instance attains equality. The one-exception instance has $T_{\max}/T(1)=(v-1)/4$. For example, at $L=2,D=8$ the full matrices at orders $7,8$ for two exceptions have ranks $945,1217$ with $945,1224$ columns. For one exception at orders $1,2$ the ranks are $27,89$ with $27,90$ columns. These counts use nodes $1$ through $17$ in $\F_2[z]/(z^6+z+1)$ with the same binary encoding and directions $1,z$. Asymptotic growth requires growing fields.

\section{Algorithmic implications}\label{compute}
A direction space of dimension $b$ contains $p^b$ elements. For an affine additive certificate, testing the offset and a basis of directions suffices for the value conditions. The derivative conditions admit a further simplification because the only positive exponents are powers of $p$.

Fix $p$. Suppose each $U_x$ is supplied by a basis $\mathcal B_x$ of size at most $b$. Put $E=\{p^i:i\ge0,\ Dp^i<mv\}$ and $r=1+|E|$. If $E$ is empty, feasibility fails. Otherwise write $B_e$ for the coefficient of $Y^e$. With $u=X-x$, the constraints on \eqref{add} are precisely
\begin{align*}
 A+\sum_{e\in E} B_e a_x^e&\equiv0\pmod{u^m},&
 \sum_{e\in E} B_e z^e&\equiv0\pmod{u^m}\quad(z\in\mathcal B_x),\\
 B_e&\equiv0\pmod{u^{m-e}}\quad(e<m,\ e\in E).
\end{align*}
The first two congruences impose the pure $X$ conditions by additivity. The positive Hasse derivatives in $Y$ isolate $B_e$ at order $e$ and otherwise vanish. Use shift $(0,(De)_{e\in E})$ and test whether the least shifted row degree is below $mv$.

Represent a congruence modulo $u^d$ by a size-$d$ Jordan block $xI+J_0$ with ones on the superdiagonal of $J_0$ and zeros elsewhere, with the constraint vector in the first column of the corresponding input block and zeros elsewhere. The block columns compute successive Hasse coefficients. For the standard representation of \cite[Eq.~(5)]{jb}, group blocks by node. Order groups by nonincreasing block count and within each group order blocks by nonincreasing length. Permute the input matrix columns in the same block order. Sorting these integer keys and copying the columns costs $\soft(r\sigma)$ for total block length $\sigma$. The total block length is at most $mv(b+r)$ and the shift sum is below $2mv$. Theorem~1.5 of \cite{jb} gives a shifted reduced basis in
\[
 \soft\big(r^{\omega-1}mv(b+r)\big).
\]
Here $\omega$ denotes a matrix multiplication exponent and the tilde suppresses logarithmic factors. For fixed $p$, repeated Frobenius powering forms the needed entries in $O(v(b+1)r)$ operations. The shift bound follows by geometric summation. The input construction fits the stated bound. Independence of the leading rows makes the minimum decisive by the same degree argument as in Lemma~\ref{extract}. Thus for fixed $m$ and $b=O(\log v)$ one obtains a decision and, if feasible, a certificate in $\soft(v)$ field operations.
\paragraph{Threshold search.} Given a cap $H$, double the order up to $H$ and bisect the first successful bracket. Put $T_*=\min(T,H)$. Every query is at most $2T_*$ and there are $O(\log(2T_*))$ queries. The field cost is
\[
 \soft\big(r_*^{\omega-1}T_*v(b+r_*)\big),\qquad r_*=1+\#\{i\ge0:Dp^i<2T_*v\}.
\]
For the two-exception family in Theorem~\ref{gap}, $T=(v-1)/2$. Taking $H\ge T$ gives a soft-quadratic upper bound there. Both bounds stop at interpolation and exclude message extraction and filtering.
\paragraph{Cost of writing a full basis.} Assume $v\ge LD$ and equal list size $L$. Take all columns $Y^j$ up to $J=\lfloor(mv-1)/D\rfloor$ and impose only the vanishing conditions over $F[X]$. For every polynomial basis matrix $M$ of this module,
\[
 \deg\det M=vL\binom{m+1}{2}.
\]
Indeed $J\ge mL-1$. At a node and $X$-order $d<m$, prescribe the $Y$-derivatives of orders below $m-d$ at its $L$ values by Chinese remaindering in $Y$ with degree below $L(m-d)$. Combine the resulting $X$-jets across nodes coefficientwise by Chinese remaindering in $X$. The resulting map onto all derivative data is surjective, with kernel the module. Smith form identifies the dimension of the quotient with the determinant degree.

At least one determinant product has degree at least this large. Storing even its entries individually as dense polynomials requires that many coefficient slots. For $D=2$, $v=2L+1$ and fixed $m$, this gives $\Omega(v^2)$ writes on the same input for which the additive algorithm uses $\soft(v)$ field operations. This comparison concerns algorithms that materialize the full dense basis. It gives no quadratic lower bound for computing one certificate.

\section{Conclusion}
For affine subspace lists, restricting the $Y$-exponents to zero and powers of $p$ preserves feasibility under the strict weighted degree bound, with all prescribed multiplicities unchanged. Thus, if no affine additive certificate exists at those orders, no unrestricted polynomial can serve as a certificate either. Feasibility depends only on the direction spaces, independently of the offsets.

For lists of equal size, the least feasible uniform multiplicity, when finite, is a power of $p$. The binary construction in Theorem~\ref{gap} shows how strongly the directions can affect this minimum. Changing one erased coordinate at a single node can raise it from $2$ to $(v-1)/2$, the maximum for the parameters of the construction.

Completeness allows the interpolation algorithm to work directly with bases of the direction spaces. For fixed characteristic $p$ and fixed uniform multiplicity $m$, given direction bases of dimension $O(\log v)$, the algorithm decides feasibility and constructs a certificate when one exists in $\soft(v)$ field operations.


\begin{thebibliography}{9}\small
\bibitem{bs} E. Ben-Sasson, S. Kopparty, and J. Radhakrishnan. Subspace polynomials and list decoding of Reed--Solomon codes. \emph{FOCS}, 207--216, 2006. \href{https://doi.org/10.1109/FOCS.2006.73}{doi:10.1109/FOCS.2006.73}.
\bibitem{ch} M. F. I. Chowdhury, C.-P. Jeannerod, V. Neiger, E. Schost, and G. Villard. Faster algorithms for multivariate interpolation with multiplicities and simultaneous polynomial approximations. arXiv:1402.0643v2.
\bibitem{gs} V. Guruswami and M. Sudan. Improved decoding of Reed--Solomon and algebraic-geometry codes. \emph{IEEE Trans. Inform. Theory} 45(6), 1757--1767, 1999. \href{https://doi.org/10.1109/18.782097}{doi:10.1109/18.782097}.
\bibitem{hu} M. Hu. Exact Reed--Solomon completion from partial-bit observations. Zenodo, 13 December 2026. \href{https://doi.org/10.5281/zenodo.25157152}{doi:10.5281/zenodo.25157152}.
\bibitem{jb} C.-P. Jeannerod, V. Neiger, E. Schost, and G. Villard. Computing minimal interpolation bases. arXiv:1512.03503v2.
\bibitem{jn} J. Jiang and K. R. Narayanan. Algebraic soft-decision decoding of Reed--Solomon codes using bit-level soft information. arXiv:cs/0611090v2.
\bibitem{kv} R. Koetter and A. Vardy. Algebraic soft-decision decoding of Reed--Solomon codes. \emph{IEEE Trans. Inform. Theory} 49(11), 2809--2825, 2003. \href{https://doi.org/10.1109/TIT.2003.819332}{doi:10.1109/TIT.2003.819332}.
\bibitem{sun} X. Sun. Stability of direct images under Frobenius morphism. arXiv:math/0608043v2, 2006.
\end{thebibliography}
\end{document}